\documentclass{article}

\usepackage[affil-it]{authblk}
\usepackage[dvipsnames]{xcolor}
\usepackage{amsfonts}
\usepackage{amsmath,amsthm,amssymb,dsfont}

\usepackage{svg}

\usepackage{enumerate}
\usepackage{graphicx}	
\usepackage{subcaption}
\usepackage[margin=3cm]{geometry}
\usepackage{url}
\usepackage{todonotes}
\usepackage{bbm}

\usepackage{tikz}
\usepackage{circuitikz}

\usetikzlibrary{arrows.meta} 
\tikzset{ meter/.append style={ draw, inner sep=10, rectangle, font=\vphantom{A}, minimum width=30, line width=.5, path picture={ \draw[black] ([shift={(.1,.3)}]path picture bounding box.south west) to[bend left=50] ([shift={(-.1,.3)}]path picture bounding box.south east); \draw[black,-{Latex[scale=0.6]}] ([shift={(0,.1)}]path picture bounding box.south) -- ([shift={(.3,-.1)}]path picture bounding box.north); } } }

\usepackage{pifont}
\usepackage{multirow}
\usepackage{makecell}

\usepackage{epsfig}
\usetikzlibrary{shapes.symbols,patterns} 
\usepackage{pgfplots}
\pgfplotsset{compat=1.10}
\usepgfplotslibrary{fillbetween}
\usetikzlibrary {decorations.pathmorphing, decorations.pathreplacing, decorations.shapes}

\definecolor{linkblue}{HTML}{001487}
\usepackage{hyperref}
\hypersetup{colorlinks=true,citecolor=linkblue,linkcolor=linkblue,filecolor=linkblue,urlcolor=linkblue,breaklinks=true}

\usepackage{nicefrac}
\usepackage{mathtools}

\usepackage{algorithm}
\usepackage{algorithmic}

\usepackage{mdframed}
\usepackage{aligned-overset}
\usepackage{circuitikz}

\theoremstyle{plain}
\newtheorem{theorem}{Theorem}[section]
\newtheorem{lemma}[theorem]{Lemma}

\theoremstyle{definition}

\newtheorem{non-example}[theorem]{Non-example}

\newcommand{\ketbra}[2]{|#1\rangle\!\langle#2|}

\usepackage{tcolorbox}
\tcolorboxenvironment{definition}{}
\tcolorboxenvironment{theorem}{colback=pink!25!white,colframe=pink!100!black}
\tcolorboxenvironment{lemma}{colback=yellow!5!white,colframe=yellow!75!black}
\tcolorboxenvironment{corollary}{colback=Dandelion!5!white,colframe=Dandelion!75!black}
\tcolorboxenvironment{proposition}{colback=Emerald!5!white,colframe=Emerald!75!black}
\tcolorboxenvironment{claim}{colback=RoyalBlue!5!white,colframe=RoyalBlue!75!black}
\tcolorboxenvironment{conjecture}{colback=red!5!white,colframe=red!75!black}
\tcolorboxenvironment{example}{colback=white,colframe=lightgray}
\tcolorboxenvironment{non-example}{colback=black!10,colframe=lightgray}
\tcolorboxenvironment{remark}{colback=white,colframe=lightgray}
\tcolorboxenvironment{question}{colback=lightgray!5!white,colframe=lightgray!75!black}

\newcommand*{\ee}{\mathrm{e}}

\newcommand*{\cC}{\mathcal{C}}

\newcommand*{\cI}{\mathcal{I}}

\newcommand*{\cN}{\mathcal{N}}
\newcommand*{\cM}{\mathcal{M}}

\newcommand*{\LOCC}{\mathrm{LOCC}}

\newcommand*{\rank}{\mathrm{rank}}

\newcommand*{\supp}{\mathrm{supp}}

\newcommand*{\tr}{\mathrm{tr}}
\newcommand*{\ket}[1]{| #1 \rangle}
\newcommand*{\bra}[1]{\langle #1 |}

\newcommand{\proj}[1]{|#1\rangle\!\langle #1|}

\newcommand{\norm}[1]{\left\lVert#1\right\rVert}

\usepackage{float}
\usepackage[nameinlink,capitalize,noabbrev]{cleveref}

 \allowdisplaybreaks

\title{A marginal bound on entanglement cost and classical capacity} 

\author[1,2]{Lukas Schmitt}
\affil[1]{\small Institute for Theoretical Physics, ETH Zurich}
\affil[2]{\small IBM Research Europe -- Zurich}
\date{\vspace{-1cm}}

\date{}

\begin{document}

\maketitle

\begin{abstract}
We show that replacing a joint state by the product of its bipartite marginals cannot increase the entanglement cost. This allows us to prove an exponentially strong converse. 
Below its cost, Alice and Bob can distinguish the target state from every preparation with less entanglement per copy by a single local test with classical communication.
The same marginal bound lets us express the classical capacity of a quantum channel in terms of entanglement cost, with the optimization over a single input state. We use this formula to give a short proof of the exponential strong converse for classical capacity and show that non-additivity and uncomputability of entanglement cost follow from recent results.
\end{abstract}
\section{Introduction}
Can correlations reduce the entanglement needed to prepare two different states? Imagine that Alice and Bob are asked to prepare a state $\rho_1$ on $A_1B_1$ and a state $\rho_2$ on $A_2B_2$. Alice holds $A_1A_2$ and
Bob holds $B_1B_2$. If the pairs must be independent, the task specifies their joint state completely. 
Now suppose that whoever receives the pairs will examine only one of them, but can choose which one. Alice and Bob must still reproduce every measurement statistic on either pair, but any correlations between the pairs would go undetected.
Clearly, Alice and Bob need at least enough entanglement to prepare either of the two states, since they can always discard the other pair. But do they really need as much entanglement as if the two pairs were required to be independent?

To compare the preparations, we count the required Bell pairs in the limit of many copies.
The entanglement cost $E_C(\omega)$ is the infimum of the asymptotic rates, in Bell pairs per copy, at which Alice and Bob can prepare $\omega^{\otimes n}$ by local operations and classical communication with vanishing trace-distance error. 
In the task above they may choose any \emph{coupling}, that is, any joint state $\omega$ with $\tr_{A_2B_2}\omega=\rho_1$ and $\tr_{A_1B_1}\omega=\rho_2$. In this case, the product state attains the minimum cost. 

\begin{theorem}[Marginal bound]\label{thm:decorrelation}
Every coupling $\omega$ of the states $\rho_1$ and $\rho_2$ satisfies
\begin{equation}
     E_C(\omega)\geq E_C(\rho_1\otimes\rho_2).
\end{equation}
\end{theorem}
\cref{thm:decorrelation} tells us that requiring the two pairs to be independent comes at no additional cost. Does this mean that Alice and Bob might as well prepare them separately? Interestingly, the answer is no. As we will see in Section 2.1, there exist states for which
\begin{equation}
    E_C(\rho_1\otimes\rho_2)<E_C(\rho_1)+E_C(\rho_2).
\end{equation}

To see what~\cref{thm:decorrelation} tells us about many pairs, suppose that all $n$ pairs of a state $\bar \rho_n$ have the same marginal $\rho$. 
Repeated application of the theorem  bounds the cost of this state by \begin{equation}
    E_C(\bar \rho_n) \geq E_C(\rho^{\otimes n})=n E_C(\rho).
\end{equation} 
Most states on $n$ systems will not have the same marginals, but often we can randomly permute the systems for free. 
In this case, every marginal is the average of the original marginals.
This observation will allow us to relate entanglement cost and classical capacity and give simple proofs for their strong converses.

\paragraph{Results}
\cref{thm:decorrelation} has the following consequences.
\begin{enumerate}[(a)]
    \setlength{\itemsep}{0pt}
    \item We express the classical capacity of a quantum channel in terms of $E_C$ by maximizing over the input to a single channel use (see~\cref{thm:capacity}).
    \item Together with recent results~\cite{WangHexagon2026,wanghexagon2}, this formula implies that $E_C$ is not additive or computable (see~\cref{sec:nonadditivity}).
    \item We prove an exponential strong converse for entanglement cost using a single test based on local operations and classical communication (see~\cref{thm:cost-converse}).
    \item We use the capacity formula to give a direct proof of the exponential strong converse for classical capacity~\cite{BeigiTomamichel2026,ChengTomamichel2026} (see~\cref{thm:channel-converse}).
\end{enumerate}
In~\cref{sec:operational} we briefly discuss the implications for operational entanglement cost and catalysis.
\medskip

The following lemma is the main step in the proof of~Theorem~\ref{thm:decorrelation}. It was originally shown for entanglement of formation by Pomeransky~\cite{Pomeransky_2003}. See also Shor~\cite{Shor_2004}. A concurrent work~\cite{MSR-marginal} independently obtained~\cref{thm:decorrelation} (private communication). Their proof is however very different from ours.

\begin{lemma}\label[lemma]{lem:pair}
For fixed states $\rho_1$ and $\rho_2$, the following statements are equivalent.
\begin{enumerate}
\item[\textup{(i)}] $E_C(\rho_1\otimes\rho_2) = E_C(\rho_1)+ E_C(\rho_2)$.
\item[\textup{(ii)}] Every coupling $\omega$ of $\rho_1$ and $\rho_2$ satisfies
      $E_C(\omega)\geq E_C(\rho_1)+ E_C(\rho_2)$.
\end{enumerate}
\end{lemma}
Two identical marginals always satisfy (i), since entanglement cost is additive on copies of the same state. To use this observation for two different states $\rho_1$ and $\rho_2$, we take two copies of their coupling and regroup the pairs.

\begin{proof}[Proof of Theorem~\ref{thm:decorrelation}]
Consider the state $\omega_{A_1 A_2 B_1 B_2}\otimes \omega_{A'_1 A'_2 B'_1 B'_2}$ where $\omega_{A_1 A_2 B_1 B_2}$ is a coupling of $\rho_1$ and $\rho_2$. 
Then let $\Omega$ be the state after Alice swaps $A_2$ with $A'_2$ and Bob swaps $B_2$ with $B'_2$. Since entanglement cost is additive on identical copies and is preserved by local swaps, we get
\begin{equation}
     2 E_C(\omega) = E_C(\omega\otimes \omega)= E_C(\Omega).
\end{equation}

\begin{center}
\begin{minipage}{.94\linewidth}
\captionsetup{type=figure}
\centering
\definecolor{copyblue}{HTML}{254D6A}
\definecolor{copybrown}{HTML}{84491F}
\begin{tikzpicture}[
  box/.style={draw,rounded corners=2.5pt,minimum width=29mm,
              minimum height=8.5mm,inner sep=3pt,align=center,font=\small},
  copy/.style={box,minimum width=33mm},
  wire/.style={-{Stealth[length=2.3mm,width=1.6mm]},line width=.9pt},
  pair/.style={fill=white,inner xsep=3pt,inner ysep=1pt,font=\small},
  first/.style={color=copyblue},
  second/.style={color=copybrown}]
 \node[copy,first,fill=copyblue!5] (copy1) at (0,0) {First copy of $\omega$};
 \node[copy,second,fill=copybrown!6] (copy2) at (0,-1.65) {Second copy of $\omega$};
 \node[box,draw=black!55] (group1) at (8.4,0)
   {First marginal\\[-1pt]$\rho_1\otimes\rho_2$};
 \node[box,draw=black!55] (group2) at (8.4,-1.65)
   {Second marginal\\[-1pt]$\rho_1\otimes\rho_2$};
 \draw[draw=black!65,rounded corners=3pt,line width=.6pt]
   ([xshift=-3mm,yshift=3mm]group1.north west) rectangle
   ([xshift=3mm,yshift=-3mm]group2.south east);
 \node[fill=white,inner xsep=3pt,inner ysep=.5pt]
   at ([yshift=3mm]group1.north) {$\Omega$};
 \draw[wire,first] ([yshift=2mm]copy1.east) -- ([yshift=2mm]group1.west)
   node[pos=.22,pair] {$A_1B_1$};
 \draw[wire,first] ([yshift=-2mm]copy1.east) -- ([yshift=2mm]group2.west)
   node[pos=.22,pair] {$A_2B_2$};
 \draw[wire,second,preaction={draw=white,line width=3.5pt}]
   ([yshift=2mm]copy2.east) -- ([yshift=-2mm]group1.west)
   node[pos=.22,pair] {$A'_2B'_2$};
 \draw[wire,second] ([yshift=-2mm]copy2.east) -- ([yshift=-2mm]group2.west)
   node[pos=.22,pair] {$A'_1B'_1$};
\end{tikzpicture}
\caption{Each arrow traces a register pair from $\omega\otimes\omega$ to its group in $\Omega$.}
\label{fig:regroup}
\end{minipage}
\end{center}
As illustrated in~\cref{fig:regroup}, $\Omega$ is a coupling of $\rho_1 \otimes \rho_2$ and $\rho_1 \otimes \rho_2$.
These identical marginals satisfy (i) of~\cref{lem:pair}, so the application of (ii) gives 
\begin{equation}
    E_C(\Omega)\geq 2 E_C(\rho_1\otimes\rho_2),
\end{equation}
which shows the theorem.
\end{proof}

\begin{proof}[Proof of~\cref{lem:pair}]
Suppose (ii) holds. Applying it to the coupling $\rho_1\otimes\rho_2$ bounds its cost from below by $E_C(\rho_1)+ E_C(\rho_2)$. Preparing the two states separately gives the corresponding upper bound and thus implies (i).

Now assume (i) and fix a coupling $\omega$. If $E_C$ drops from $\rho_1\otimes\rho_2$ to $\omega$, convexity of $E_C$~\cite{Donald_2002} forces it to rise at least linearly in the opposite direction. To bound this rise, we consider the state
\begin{equation}
    \sigma_t=\rho_1\otimes\rho_2+t(\rho_1\otimes\rho_2-\omega),\qquad t>0.
\end{equation}
For sufficiently small $t$ this is a state since $\supp \, \omega \subseteq \supp(\rho_1 \otimes \rho_2)$.
Convexity of $E_C$ then leads to
\begin{equation}\label{eq:convexity}
 t\,\bigl[E_C(\rho_1\otimes\rho_2)-E_C(\omega)\bigr]
 \leq E_C(\sigma_t)-E_C(\rho_1\otimes\rho_2).
\end{equation}
Under (i), it is then enough to show that $E_C(\sigma_t)\leq E_C(\rho_1)+E_C(\rho_2)+o(t)$.

To obtain this bound, we need an extension of $\sigma_t$ with a special property. Although $\sigma_t$ differs from $\rho_1 \otimes\rho_2$ at first order in $t$, we would like its two purified marginals to differ from fixed purifications of $\rho_1,\rho_2$ only at second order. We can then use nearly optimal preparation strategies for $\rho_1$ and $\rho_2$, with only a second-order overhead. To this end, choose purifications $\ket{\phi_i}$ of $\rho_i$ on $A_iB_iR_i$, with $\dim R_i=\rank \, \rho_i$, set $\ket{\phi}=\ket{\phi_1} \otimes\ket{\phi_2}$ and use $\phi$ and $\phi_i$ for the corresponding density matrices. Then we define
\begin{equation}
    \ket{v} =  \bigl[(\omega-\rho_1\otimes\rho_2)(\rho_1^{-1}\otimes\rho_2^{-1}) \otimes I_{R_1R_2}\bigr]\ket{\phi} .
\end{equation}
Here the inverses are taken on the supports of $\rho_i$.
One can easily check that the following relations hold:
\begin{equation}
     \tr_{R_1R_2}(|v\rangle\langle\phi|)=\omega-\rho_1\otimes\rho_2,
     \qquad \tr_{A_jB_jR_j}(|v\rangle\langle\phi|)=0\quad (j=1,2).
\end{equation}
In particular, this also means $\langle\phi|v\rangle=0$.\\

Now let us introduce $X_t = \phi - \tfrac{t}{2}\bigl(\ket{v}\bra{\phi}+ \ket{\phi}\bra{v}\bigr)$, which immediately gives
\begin{equation}
    \tr_{R_1 R_2} X_t = \sigma_t, \qquad
    \tr_{A_jB_jR_j}X_t = \phi_i, \qquad \{i,j\} = \{1,2\}
\end{equation}
If $X_t$ were a state, we could use it as an extension to $\sigma_t$ without making a mistake by using the optimal entanglement of formation strategies for $\rho_1$ and $\rho_2$. But since it is not positive, we have to modify $X_t$ a bit. Define $W = (\rho_1\otimes\tr_{A_1B_1}\phi_1) \otimes (\rho_2\otimes\tr_{A_2B_2}\phi_2)$ and pick $c$ such that $\proj v \leq cW$. This is possible for finite values because $v$ lies in the support of $W$. Then we introduce
\begin{equation}\label{eq:extension}
    \widehat\sigma_t=(1-ct^2)\phi-\frac{t}{2}\bigl(\ket{v}\bra{\phi}+ \ket{\phi}\bra{v}\bigr) +ct^2 W .
\end{equation}
It has trace one because $\langle\phi|v\rangle=0$ and expanding $(\ket\phi -t \ket v)(\bra \phi -t\bra v)\geq0$ shows that the cross term being subtracted is bounded above by
$\tfrac{1}{2}\phi+\tfrac{1}{2} t^2|v\rangle\langle v|$. 
Hence
$\widehat\sigma_t\geq(\tfrac{1}{2}-ct^2)\phi+\tfrac{1}{2} ct^2 W\geq 0$
for $ct^2\leq\tfrac{1}{2}$. Taking partial traces in \cref{eq:extension} then gives
\begin{equation}\label{eq:marginal}
 \begin{aligned}
  \tr_{R_1R_2}\widehat\sigma_t &= \sigma_t,\\
  \tr_{A_jB_jR_j}\widehat\sigma_t
   &=(1-ct^2)\phi_i+ct^2\bigl(\rho_i\otimes\tr_{A_i B_i}\phi_i\bigr)
 \end{aligned}
\end{equation}
The $i$-th marginal of $\hat{\sigma}_t$ therefore differs from $\phi_i$ only at second order in $t$, which is what we wanted to bound $E_C(\sigma_t)$ tightly enough.

Entanglement cost can be calculated as the regularization of entanglement of formation
\begin{equation}
     E_C(\rho) = \lim_{n \to \infty} \frac{1}{n} E_F(\rho^{\otimes n}), \qquad E_F(\rho) = \min_{\rho=\sum_x p_x\proj {\psi_x}} \sum_x p_x \, H(A)_{\psi_x},
\end{equation}
where one optimizes over all possible pure state ensembles.
Alternatively, one can encode the ensemble in a classical register and express $E_F$ as an optimization over rank-one POVMs acting on a purification system~\cite{HUGHSTON-Jozsa-Wootters}.
\begin{equation}
     E_F(\rho) =\min_{\cM} H(A|X)_{(\cI_{AB}\otimes \cM_R)(\phi)},
\end{equation}
where $\phi$ is a purification of $\rho$.
For a fixed $n$, let us take the optimizer $\cM_i$ corresponding to $\rho_i^{\otimes n}$. 
Their classical outcomes $x$ are recorded in $X_i$ and prepare the pure state $\psi_{i,x}$ on $A_i^nB_i^n$ with probability $p_{i,x}$. Thus
\begin{equation}\label{eq:ensemble}
    E_F(\rho_i^{\otimes n}) = \sum_x p_{i,x}\,H(A_i^n)_{\psi_{i,x}}, \qquad \text{and} \qquad 
    (\cI \otimes\mathcal M_i)(\phi_i^{\otimes n})
   =\sum_x p_{i,x}\,\psi_{i,x}\otimes\proj{x}_{X_i}.
\end{equation}

Now let us introduce a system $C$ that purifies $\widehat \sigma_t^{\otimes n}$ and apply $\cM_1$ and $\cM_2$ to the registers $R_1^n R_2^n$. It does not really matter what we do on the extension $C$, so here we will just do a measurement in some orthonormal basis ($\cC$). Let us call the purification $\Phi$ and the classical outcomes $(X_1,X_2,Y)$. Since this is a particular measurement on a purification of $\sigma_t^{\otimes n}$, we get
\begin{align}
     E_F(\sigma_t^{\otimes n}) &\leq H(A_1^nA_2^n \mid X_1 X_2 Y)_{(\cI \otimes \cM_1 \otimes \cM_2 \otimes \cC)(\Phi)} \\
     &\leq H(A_1^nA_2^n\mid X_1X_2)_\theta\\
     &\leq H(A_1^n\mid X_1X_2)_\theta+H(A_2^n\mid X_1X_2)_\theta\\
     &\leq H(A_1^n\mid X_1)_\theta+H(A_2^n\mid X_2)_\theta ,
\end{align}
where we introduced the state $\theta = (\cI \otimes \cM_1 \otimes \cM_2) (\widehat \sigma_t^{\otimes n})$ and used that classical conditioning can only decrease entropy together with subadditivity. All that is left now is to relate $H(A_i^n\mid X_i)_\theta$ to $H(A_i^n\mid X_i)_{(\cI \otimes \cM_i)(\phi_i^{\otimes n})}$.

From~\cref{eq:marginal}, we see that the marginal of $\widehat \sigma_t$ can be seen as starting with the state $\phi_i$ and then with probability $ct^2$ tracing out $A_iB_i$ and replacing it with $\rho_i$. Since this operation leaves $R_i$ alone, it will commute with the measurement $\cM_i$. Applying the measurement first then leads to $\psi_{i,x}$ with probability $p_{i,x}$ (see~\cref{eq:ensemble}) and afterwards, we replace each of its $n$ register pairs independently with probability $ct^2$.

Let $J\subseteq\{1,\ldots,n\}$ record exactly which positions were replaced. We first bound the entropy when these positions are known. Forgetting which positions were replaced can then increase the entropy by at most the entropy of $J$.
Then the state $\theta_i^x$ on $A_i^nB_i^n$ conditioned on $X_i=x$ is
\begin{equation}
    \theta_i^x=\sum_{J\subseteq\{1,\ldots,n\}}p(J)\,\theta_i^{x,J},\qquad \text{and} \qquad 
 \theta_i^{x,J}=\bigl(\tr_{A_i^J B_i^J}\psi_{i,x}\bigr) \otimes\rho_i^{\otimes |J|},
\end{equation}
where $p(J)$ denotes the probability for a particular subset $J$.
Let the new copies occupy the registers $A_i^J B_i^J$, and $J^c$ indexes the untouched positions. Then we have
\begin{align}
 H(A_i^n)_{\theta_i^{x,J}}
 &= H(A_i^{J^c})_{\psi_{i,x}} + |J|H(A_i)_{\rho_i}\\
 &\leq H(A_i^n)_{\psi_{i,x}}+H(A_i^J)_{\psi_{i,x}}+|J|H(A_i)_{\rho_i}\\
 &\leq H(A_i^n)_{\psi_{i,x}}+2|J|\log\dim A_i . \label{eq:entropy-bound}
\end{align}
where the first step follows from additivity, the second from Araki--Lieb and the last by trivially bounding the entropy from above.
Once we then also average over the distribution of $J$, we obtain
\begin{align}
     H(A_i^n)_{\theta_i^x}
     &\leq H(J)_p+\sum_J p(J)\,H(A_i^n)_{\theta_i^{x,J}}\\
     &\leq H(J)_p+H(A_i^n)_{\psi_{i,x}}+2nct^2\log\dim A_i,
\end{align}
where in the last step we used~\cref{eq:entropy-bound} and that the expected number
of replaced positions is $nct^2$.
Since $X_i$ is classical we then find:
\begin{align}
     H(A_i^n\mid X_i)_\theta
     &=\sum_x p_{i,x}\,H(A_i^n)_{\theta_i^x}\\
     &\leq \sum_x p_{i,x} H(A_i^n)_{\psi_{i,x}} + H(J) + 2nct^2 \log \dim A_i \\
     &= E_F(\rho_i^{\otimes n})+H(J)_p+2nct^2\log\dim A_i .
\end{align}
where the equality follows from the choice of measurement in~\cref{eq:ensemble}.

Since each position belongs to $J$ independently with probability $ct^2$, we get
\begin{equation}
 \frac{1}{n} H(J)_p =-ct^2\log(ct^2)-(1-ct^2)\log(1-ct^2) =O\bigl(t^2\log(1/t)\bigr).
\end{equation}
Putting everything together, dividing by $n$ and using
$E_C(\rho)=\lim_{n\to\infty}n^{-1}E_F(\rho^{\otimes n})$ \cite{Hayden_2001}, we get $E_C(\sigma_t)\leq E_C(\rho_1)+E_C(\rho_2)+O(t^2\log(1/t))$.
By (i), dividing \eqref{eq:convexity} by $t$ and taking $t\downarrow 0$, we get
$E_C(\omega)\geq E_C(\rho_1)+E_C(\rho_2)$.
\end{proof}

\section{Entanglement cost and channel capacity}
The unassisted classical capacity $C(\mathcal N)$ is the largest rate in bits per channel use at which classical information can be sent over a quantum channel $\cN$ with vanishing error.
Since sending a message as a pure state creates a pure state between receiver $B$ and environment $E$, the information content of $B$ is related to the entanglement between $E$ and $B$. When the sender encodes messages across many channel uses,~\cref{thm:decorrelation} lets us express the capacity in terms of the entropy of $B$ and the entanglement cost of $BE$ of a single state.
The difficulty of the potentially unbounded channel uses is of course still there, but now hidden in $E_C$.

\begin{theorem}[Classical capacity]\label{thm:capacity}
Let $\mathcal N:A\to B$ be a finite-dimensional quantum channel. Choose an isometry $V:A\to B\otimes E$ such that
$\mathcal N(\rho)=\tr_E(V\rho V^\dagger)$. Then
\begin{equation}
    C(\cN)=\max_{\rho}
       \bigl[H(\cN(\rho))-E_C(V\rho V^\dagger)\bigr]
\end{equation}
\end{theorem}

\begin{proof}[Proof of Theorem~\ref{thm:capacity}]
As shown in~\cite{Holevo} and~\cite{SW}, the classical capacity can be written as
\begin{equation}\label{eq:block-capacity}
    C(\cN)=\lim_{n\to\infty}\frac{1}{n}\max_{\rho_n} \chi_{\cN^{\otimes n}}(\rho_n),
\end{equation}
with
\begin{align}
    \chi_{\cN^{\otimes n}}(\rho_n) &= H(\mathcal N^{\otimes n}(\rho_n))
    -\min_{\{p_x,\psi_x\}:\,\sum_x p_x\psi_x=\rho_n} \sum_x p_x H(\mathcal N^{\otimes n}(\psi_x))\\
    &= H(\mathcal N^{\otimes n}(\rho_n))-E_F\bigl(V^{\otimes n}\rho_n (V^\dagger)^{\otimes n}\bigr).
\end{align}
The last line is sometimes also called the Matsumoto--Shimono--Winter identity \cite[Theorem~1]{MSW}.

Let us now pick a maximizing $\rho_n$. For each permutation $\pi$ of the $n$ inputs, let $U_\pi$ be the unitary that permutes their registers.
Then let us define the symmetrized state
\begin{equation}
    \bar\rho_n=\frac{1}{n!}\sum_{\pi\in S_n}U_\pi\rho_n U_\pi^\dagger .
\end{equation}
Permuting the uses of the same channel leaves $\chi_{\cN^{\otimes n}}$ invariant.
Moreover, $\chi_{\cN^{\otimes n}}$ is concave because $H$ is concave and $E_F$ is
convex. Thus the symmetrized input also attains the maximum,
\begin{equation}
     \chi_{\cN^{\otimes n}}(\rho_n)\geq\chi_{\cN^{\otimes n}}(\bar\rho_n)\geq
     \frac{1}{n!}\sum_{\pi\in S_n}\chi_{\cN^{\otimes n}}(U_\pi\rho_n U_\pi^\dagger) = \chi_{\cN^{\otimes n}}(\rho_n).
\end{equation}
Now, let us define the marginal of each subsystem as $\rho$. Then we have
\begin{equation}
     (\bar\rho_n)_{A_i}=\frac{1}{n}\sum_{j=1}^n(\rho_n)_{A_j}=:\rho,\qquad \text{and} \qquad 
     \bigl(V^{\otimes n}\bar\rho_n(V^\dagger)^{\otimes n}\bigr)_{B_iE_i} = V\rho V^\dagger .
\end{equation}
Tracing out $E_i$ gives $\mathcal N(\rho)$ at each output. Entropy
subadditivity and Theorem~\ref{thm:decorrelation} then give
\begin{align}
     H(\mathcal N^{\otimes n}(\bar\rho_n))&\leq nH(\mathcal N(\rho)),\\
     E_F\bigl(V^{\otimes n}\bar\rho_n(V^\dagger)^{\otimes n}\bigr)
     &\geq E_C\bigl(V^{\otimes n}\bar\rho_n(V^\dagger)^{\otimes n}\bigr)\\
     &\geq E_C\bigl((V\rho V^\dagger)^{\otimes n}\bigr)=nE_C(V\rho V^\dagger),
\end{align}
where the last inequality follows from~\cref{thm:decorrelation}. For the Holevo information, this gives 
\begin{equation}
    \chi_{\cN^{\otimes n}}(\bar\rho_n)/n\allowbreak\leq H(\mathcal N(\rho))-E_C(V\rho V^\dagger).
\end{equation} 
Maximizing over inputs then gives the upper bound on~\cref{eq:block-capacity}.

For the lower bound, take any product input $\rho^{\otimes n}$. By regularization of $E_F$~\cite{Hayden_2001}, we get
\begin{equation}
    C(\mathcal N)\geq\lim_{n\to\infty}\frac{1}{n} \chi_{\cN^{\otimes n}}(\rho^{\otimes n})
     = H(\mathcal N(\rho))-\lim_{n\to\infty}        \frac{E_F((V\rho V^\dagger)^{\otimes n})}{n}
     = H(\mathcal N(\rho))-E_C(V\rho V^\dagger).
\end{equation}
Maximizing over $\rho$ then gives the lower bound. The maximum is  attained, because the input state space is compact and
both entropy and entanglement cost are continuous in finite dimensions
\cite[Corollary~4]{Winter_2016}.
\end{proof}
\subsection{Consequences for entanglement cost}\label{sec:nonadditivity}
\cref{thm:capacity} brings us back to a question from the introduction. Can it cost less entanglement to prepare two independent states together than to prepare them separately? A recent result on Hexagonmath~\cite{WangHexagon2026} constructed two channels $\cN_1, \cN_2$ for which
\begin{equation}
    C(\cN_1\otimes\cN_2)>C(\cN_1)+C(\cN_2) .
\end{equation}
We show that any such pair of channels gives two states for which
\begin{equation}
    E_C(\rho_1 \otimes \rho_2 ) < E_C(\rho_1 ) + E_C(\rho_2) .
\end{equation}

\begin{proof}
Choose an input attaining the maximum in~\cref{thm:capacity} for $\cN_1\otimes\cN_2$. Let $\omega$ be the joint state of the two receivers and their environments after applying the channel isometries, and let $\rho_i$ be the marginal $\rho_i=\omega_{B_iE_i}$. The marginal input on $A_i$ produces $\rho_i$, so~\cref{thm:capacity} for $\cN_i$ gives $C(\cN_i)\geq H(B_i)_{\rho_i}-E_C(\rho_i)$. For the joint channel, subadditivity of entropy and~\cref{thm:decorrelation} give
\begin{align*}
    C(\cN_1\otimes\cN_2)
    &=H(B_1B_2)_\omega-E_C(\omega)\\
    &\leq H(B_1)_{\rho_1}+H(B_2)_{\rho_2}-E_C(\rho_1\otimes\rho_2).
\end{align*}
Subtracting the individual capacities gives
\begin{equation}
    0<C(\cN_1\otimes\cN_2)-C(\cN_1)-C(\cN_2)
    \leq E_C(\rho_1)+E_C(\rho_2)-E_C(\rho_1\otimes\rho_2).
\end{equation}
\end{proof}
It also settles a question on the computability of $E_C$. If we could compute it, the classical capacity would be also computable. But as recently shown on Hexagonmath~\cite{wanghexagon2}, the classical capacity is uncomputable.

\section{Strong converses}
Despite its conceptual simplicity, ~\cref{thm:decorrelation} has powerful consequences for entanglement cost and capacity. In both cases we can randomly permute a state for free, allowing us to prove exponential strong converses for both quantities. 

\subsection{Strong converse for entanglement cost}
Suppose Alice and Bob are given $n$ pairs of systems and they want to distinguish the state $\rho^{\otimes n}$ with $E_C(\rho)> R$ from a state prepared using at most $\lfloor nR\rfloor$ Bell pairs. And all they can use to do so are local operations and classical communication (LOCC).
Then the following theorem shows they can do this with a single test and exponentially vanishing error probability.

\begin{theorem}[Exponential strong converse for entanglement cost]\label{thm:cost-converse}
Let $\rho$ be a state on $AB$ and let $0\leq R<E_C(\rho)$.
There is a $c>0$ such that, for all sufficiently large $n$, a single binary LOCC test $M_n$ satisfies
\begin{equation}
    \underbrace{\tr[(I-M_n)\rho^{\otimes n}]}_{\text{probability of rejecting the target}} 
    +\underbrace{\tr(M_n\sigma_n)}_{\text{probability of accepting the preparation}} \leq e^{-cn}
\end{equation}
for every state $\sigma_n$ on $A^nB^n$ that Alice and Bob can prepare by LOCC from at most $\lfloor nR\rfloor$ Bell pairs.
In particular, this means
\begin{equation}
 \frac{1}{2}\norm{\rho^{\otimes n}-\sigma_n}_1
 \geq  \frac{1}{2}\norm{\rho^{\otimes n}-\sigma_n}_{\LOCC}\geq 1-e^{-cn},
\end{equation}
where $\norm{\cdot}_\LOCC$ is the LOCC norm.
\end{theorem}
We first show how to distinguish $\rho$ from states of lower
entanglement cost by testing a single pair.
\begin{lemma}\label[lemma]{lem:dilution-test}
For $0\leq r<E_C(\rho)$ there is a binary LOCC test $T$ such that
\begin{equation}
     p:= \tr(T\rho)>q := \max_{\sigma:\,E_C(\sigma)\leq r}\tr(T\sigma).
\end{equation}
\end{lemma}
\begin{proof}
Alice and Bob each choose a local measurement for which the POVM elements span the Hermitian operators on their system (informationally complete). This means the outcome probabilities uniquely determine an unknown quantum state.

The states of entanglement cost at most $r$ form a compact convex set by continuity \cite[Corollary~4]{Winter_2016} and convexity of $E_C$.
Because of linearity of measurements, the output distributions of these states form a compact convex set as well. The distribution of $\rho$ lies outside this set, since the joint measurement determines the state. 
The separating hyperplane theorem then gives a real coefficient for each joint outcome such that the average coefficient on $\rho$ exceeds its average on every state of cost at most $r$. 
Shifting and rescaling of these coefficients into $[0,1]$ preserves the strict inequality. 
Given a joint outcome, Alice and Bob accept with probability equal to its coefficient. Their acceptance probability is then precisely the average appearing in the inequality.
\end{proof}

\begin{proof}[Proof of Theorem~\ref{thm:cost-converse}]
Fix $R<r<E_C(\rho)$. By~\cref{lem:dilution-test}, there is a
test $T$ that accepts $\rho$ with probability $p$ and accepts every
state of cost at most $r$ with probability at most $q<p$.
Alice and Bob will apply $T$ to a fraction of the $n$ pairs. For this, choose $0<\delta<1$ small enough such that $R/(1-\delta)<r$.
The reason for this is that conditioning on a test outcome can leave all the entanglement in the remaining pairs. As long as at least $(1-\delta)n$ pairs remain, even the full amount of $\lfloor nR \rfloor$ Bell pairs of entanglement leads to less than $r$ ebits per remaining pair on average.

Now let Alice and Bob apply the same random permutation to their systems. This leaves $\rho^{\otimes n}$ invariant, but $\sigma_n$ becomes 
\begin{equation}
    \bar\sigma_n=\frac{1}{n!}\sum_{\pi\in S_n} U_\pi\sigma_n U_\pi^\dagger ,
\end{equation}
where $S_n$ is the permutation group and $U_\pi$ permutes the pairs according to $\pi$.
Now Alice and Bob apply $T$ to the first $\lfloor\delta n\rfloor$ pairs and store the result in $X_i$.
Let us denote $X_i=1$ if the test on the $i$-th pair accepts and $X_i=0$ otherwise. Their total LOCC test $M_n$ then accepts if the fraction of acceptances is at least $(p+q)/2$.
In the case the state is $\rho^{\otimes n}$, each test acts on a separate copy of $\rho$ and each single target test accepts with probability $p$.
In case the state is $\bar\sigma_n$, the pairs can be correlated. Therefore learning the first few test results could change the probability that the next test accepts. However, as we will now show,~\cref{thm:decorrelation} guarantees that this probability will be at most $q$. Suppose we obtained the outcomes $x_1,\dots, x_{i-1}$. Since we symmetrized the state, the remaining state $\omega$ on the $m=n-i+1$ pairs will still be permutation invariant. Let us denote its common marginal as $\tau$. Then we get 
\begin{equation}
    m E_C(\tau)=E_C(\tau^{\otimes m})\leq E_C(\omega) \leq E_F(\omega)\leq nR,
\end{equation}
where the first inequality follows from~\cref{thm:decorrelation}. The last inequality holds since the logarithm of the Schmidt number is an upper bound to entanglement of formation~\cite{Terhal_2000} and $\LOCC$ cannot increase the initial Schmidt number of $2^{\lfloor nR \rfloor}$.

Since $m\geq (1-\delta)n$, we have $E_C(\tau)\leq R/(1-\delta)<r$.
The test $T$ from~\cref{lem:dilution-test} then satisfies
\begin{equation}\label{eq:cost-next-test}
    \Pr_{\bar\sigma_n}(X_i=1\mid X_1=x_1,\ldots,X_{i-1}=x_{i-1})
       =\tr(T\tau)\leq q.
\end{equation}
We can therefore bound the outcomes of all $\lfloor \delta n \rfloor$ tests on $\sigma_n$ with a binomial distribution of $q$. 
So distinguishing $\rho^{\otimes n}$ and $\sigma_n$ can be reduced to distinguishing two binomial distributions. 
Since we set $\tfrac{p+q}{2}$ to be the threshold between acceptance and rejection, Hoeffding's inequality~\cite{Hoeffding} gives us
\begin{equation}
     \tr[(I-M_n)\rho^{\otimes n}]\leq \ee^{-\lfloor\delta n\rfloor(p-q)^2/2} \qquad  \text{and}
     \qquad \tr(M_n\sigma_n)\leq \ee^{-\lfloor\delta n\rfloor(p-q)^2/2},
\end{equation}
which for some $c>0$ shows the theorem. 
The bounds on the trace distance and LOCC norm then follow from their operational interpretation as optimizations over measurements.
\end{proof}
The proof actually shows something slightly stronger. Alice and Bob can use fixed, informationally complete local measurements, independently on every pair. All dependence on the target state and the rate can be pushed to classical postprocessing.
Furthermore, they only need one-way classical communication. Alice can simply send her measurement outcomes to Bob, who performs the entire statistical test.

\subsection{Strong converse for classical capacity}
At a rate above the classical capacity, how likely is the receiver to decode the message correctly after $n$ channel uses? 
This question was first answered in~\cite{BeigiTomamichel2026} and~\cite{ChengTomamichel2026}. Here, we show that~\cref{thm:decorrelation} and~\cref{thm:capacity} also give the right ingredients to prove an (exponentially) strong converse. 

Consider a code for $M$ equally likely messages that are sent over the quantum channel $\cN:A\to B$. To send message $x$, the sender prepares a state $\rho_x$ on $A^n$. 
To decode it, the receiver measures $B^n$ with a positive operator-valued measure (POVM) $\{\Lambda_x\}_{x=1}^M$, where $\Lambda_x\geq 0$ and $\sum_x\Lambda_x=I$.
The average probability of decoding correctly is then given by
\begin{equation}
    P_{\rm succ}=\frac{1}{M}\sum_{x=1}^M
        \tr\bigl[\Lambda_x\,\cN^{\otimes n}(\rho_x)\bigr].
\end{equation}
\begin{theorem}[Exponential strong converse for classical capacity]
\label{thm:channel-converse}
Let $\cN:A\to B$ be a finite-dimensional quantum channel and let
$R>C(\cN)$. There is a $c>0$ such that every unassisted code with
$M\geq 2^{nR}$ satisfies $P_{\rm succ}\leq e^{-cn}$ for all
sufficiently large $n$.
\end{theorem}

\begin{proof}[Proof of Theorem~\ref{thm:channel-converse}]
Fix $C(\cN) < r < R$ and consider a code with $M\geq 2^{nR}$ messages and $P_{\rm succ}>0$. For each message $x$, we can take the input to be pure, since its decoding probability is linear in the input state. Then let $\ket{\psi_x}$ be the resulting state on $B^nE^n$ after the application of the isometry $V^{\otimes n}$ from~\cref{thm:capacity}. 
If after decoding each pair $B_iE_i$  would still lie in the range of $V$, we could use~\cref{thm:capacity} together with~\cref{thm:decorrelation} to show a converse. But since the decoding with $\Lambda_x$ can change the state, this is not directly possible.

To circumvent this, let us define the projector $P = V V^\dagger$ onto the range of $V$ and the projector $P_J$ that acts as $P$ on each position in $J$ and as identity on the rest. The probability of decoding correctly followed by passing the test $P_J$ is then given by $Q_J$, which fulfills
\begin{align}
    Q_J &= \frac{1}{M} \sum_x  \bra{\psi_x}\sqrt{\Lambda_x} P_J  \sqrt{\Lambda_x} \ket{\psi_x} \\
    &\geq \frac{1}{M} \sum_x \bra{\psi_x}\sqrt{\Lambda_x} \ketbra{\psi_x}{\psi_x}  \sqrt{\Lambda_x} \ket{\psi_x} \\
    &\geq \frac{1}{M} \sum_x \bigl( \bra{\psi_x}\Lambda_x \ket{\psi_x}\bigr)^2 \\
    &\geq \left( \frac{1}{M}  \sum_x  \bra{\psi_x}\Lambda_x \ket{\psi_x}\right)^2 = P_{\rm succ}^2 \, .
\end{align}
The first inequality follows from $P_J \ket{\psi_x} = \ket{\psi_x}$, the second from $\sqrt{\Lambda_x} \geq \Lambda_x$ and the last from convexity of the square.

Let us return for a second to the case of a single state.
If a state $\tau$ lies in the range of $V$ or equivalently $\tr[P\tau]=1$, we have $P \tau P = \tau$, and by~\cref{thm:capacity} $H(B)_\tau - E_C(\tau) \leq C(\cN)$. But since $r>C(\cN)$, continuity of $H$, $E_C$ and compactness of the state space, allow us for some $\tr[P\tau]$ that is close enough to $1$, to still get the bound $H(B)_\tau - E_C(\tau) \leq r$. So we can choose some $s>0$ independent of the code, such that
\begin{equation}
    \tr[P\tau] \geq 2^{-s} \, \implies H(B)_\tau - E_C(\tau) \leq r .
\end{equation}

Returning to the case of $n$ systems, let us choose $J$ such that after correctly decoding followed by passing the test $P_J$, every other pair has a conditional probability of passing that is at least $2^{-s}$. Such a $J$ can be constructed from an empty set by repeatedly adding $i \notin J$ as long as it has conditional probability
\begin{equation}
    \frac{Q_{J\cup \{i\} }}{Q_J} \leq 2^{-s} .
\end{equation}
Since the initial probability for an empty $J$ is given by $P_{\rm succ}$, it is easy to see that by multiplying by these conditional probabilities over the $|J|$ additions and using the previous lower bound, we get
\begin{equation}
    P_{\rm succ}^2 \leq Q_J \leq  2^{-s|J|} P_{\rm succ}  \, , \label{eq:J-bound}
\end{equation}
which implies $|J| \leq -\log P_{\rm succ}/{s}$. 
Let us now consider the case that we decoded correctly and passed the  test $P_J$. We then store the message in a classical register $\mathsf M$ and call the post-measurement state on $B^n E^n$ $\omega$. Then we can define a state $\bar \omega = \tfrac{1}{n} \sum_i \omega_{B_i E_i}$, which is an average over all the marginals of $\omega$. For each $i\in J$, these marginals pass the test $P$ with probability one, and for $i \notin J$ with probability of at least $2^{-s}$. Therefore, we get $\tr[P \bar \omega] \geq 2^{-s}$ and thus $H(B)_{\bar \omega} - E_C(\bar \omega) \leq r $. We can use this to bound how much information $B^n$ contains about the message.

Conditioned on a specific message, the state on $B^nE^n$ is pure, so tracing $\mathsf M$ out gives a pure state decomposition of 
$\omega$. Therefore we find
\begin{equation}
    H(B^n|\mathsf M) \geq E_F(\omega) \geq E_C(\omega) \geq nE_C(\bar \omega)
\end{equation}
where the last inequality follows analogously to the previous proofs where randomly permuting $\omega$ leads to marginals $\bar \omega$. This does not increase entanglement cost and by~\cref{thm:decorrelation} gives the inequality.
By subadditivity and concavity of entropy, we also have $H(B^n)_\omega\leq nH(B)_{\bar\omega}$ which together gives
\begin{align}
    I(\mathsf M:B^n) &=H(B^n)_\omega-H(B^n|\mathsf M)\nonumber\\
       &\leq n\bigl[H(B)_{\bar\omega}-E_C(\bar\omega)\bigr] \leq nr.\label{eq:channel-info-upper}
\end{align}
So $B^n$ contains at most $nr$ bits about the message.

Let us now define $E_J$ which consists of the tested environment registers. In the following, we will show that $I(\mathsf M:B^nE_J) \geq \log(M Q_J)$. Using the chain rule will then allow us to prove the strong converse.

Let $p_x$ be the probability of a message $x$ after conditioning on correct decoding and passing the test $P_J$ and let $\omega^x$ be the state on $B^n E_J$. Given message $x$, correct decoding and passing $P_J$ then has probability $MQ_J p_x$, since the messages were initially uniform.

The mutual information with a classical register can be written as
\begin{align}
    I(\mathsf M:B^nE_J) = \sum_x p_x D\bigl(\omega^x \| \omega_{B^nE_J} \bigr) ,
\end{align}
with $\omega_{B^nE_J} = \sum_x p_x \omega^x$.
Using $D(\rho\|\sigma)\geq -\log F(\rho,\sigma)^2$~\cite[Appendix~B]{FR14}, where $F(\rho,\sigma) = \norm{\sqrt{\rho}\sqrt{\sigma}}_1$,  allows us to make use of Cauchy-Schwarz to bound this term further. 

By Uhlmann's theorem, the fidelity is the largest overlap between purifications of $\omega^x$ and $\omega_{B^nE_J}$, and since $\tfrac{P_J\sqrt{\Lambda_x}\ket{\psi_x}}{\sqrt{MQ_Jp_x}}$ is a purification of $\omega^x$, we get
\begin{align}
    F\bigl(\omega^x,\omega_{B^nE_J}\bigr)^2  = \max_{\ket{\phi}} \frac{\bigl|\bra{\psi_x}\sqrt{\Lambda_x}P_J\ket{\phi}\bigr|^2 }{M Q_J p_x}
    \leq \max_{\ket{\phi}} \frac{\bigl\|\sqrt{\Lambda_x}P_J\ket{\phi}\bigr\|^2}{MQ_Jp_x}
     =\frac{\tr\!\left[\omega_{B^nE_J}P_J\Lambda_xP_J\right]}{MQ_Jp_x}, 
\end{align}
where the inequality is Cauchy-Schwarz. 
Then we get
\begin{align}
    I(\mathsf M:B^nE_J) &= \sum_x p_x D\bigl(\omega^x \| \omega_{B^nE_J} \bigr) \\
    &\geq - \sum_x p_x \log F\bigl(\omega^x ,\omega_{B^nE_J} \bigr)^2 \\
    &\geq -\log \left(\sum_x p_x F\bigl(\omega^x ,\omega_{B^nE_J} \bigr)^2 \right)\\
    &\geq -\log \left(\sum_x p_x \frac{\tr\!\left[\omega_{B^nE_J}P_J\Lambda_xP_J\right]}{MQ_Jp_x} \right)\\
    &\geq \log MQ_J \,,
\end{align}
where the last step used $\sum_x P_J \Lambda_x P_J \leq I$.

Using the chain rule for mutual information and a dimension bound, we obtain
\begin{align}
    \log MQ_J &\leq I(\mathsf M:B^nE_J) = I(\mathsf M:B^n) + I(\mathsf M:E_J|B^n) \\
    &\leq I(\mathsf M:B^n) + 2|J| \log \dim E \leq nr + 2|J| \log \dim E 
\end{align}
Using $\log M \geq nR$ and~\cref{eq:J-bound} then leads to
\begin{equation}
    n(R-r) \leq \left(2 + \frac{2\log \dim E}{s} \right) \log \frac{1}{P_{\rm succ}},
\end{equation}
or in other words, there exists a $c>0$ such that $P_{\rm succ} \leq e^{-cn}$ independently of the code.

\end{proof}

\section{Operational entanglement cost and catalysis}\label{sec:operational}

How can we check whether Alice and Bob have prepared $n$ copies of $\rho$? Even if a tomography test accepts, the pairs may still be correlated. In~\cite{MazzolaRenner2026}, Mazzola and Renner introduced the operational entanglement cost $\widetilde E_C(\rho)$ to account for this possibility. They showed that $\widetilde E_C(\rho)\leq E_C(\rho)$ and asked whether equality holds for every mixed state.~\cref{thm:decorrelation} shows that this is the case.
Correlations between the pairs may go undetected, but they do not make the preparation cheaper. 

A similar question arises when Alice and Bob borrow an entangled state as a catalyst. Returning the catalyst in its original state fixes only its marginal. Can Alice and Bob save Bell pairs by allowing the catalyst to become correlated with the systems they prepare?
Ao, Philip and Streltsov~\cite[Corollary~4]{AoPhilipStreltsov2026} showed that the asymptotic cost with such a catalyst equals the cost of preparing $n$ pairs when only the state of each pair has to approach $\rho$. This brings us back to the question from the introduction. The same marginal bound implies that even with a catalyst, Alice and Bob need $E_C(\rho)$ Bell pairs per copy in the limit of vanishing error.

\paragraph{Acknowledgments} We thank David Sutter and Yuma Stäubli for useful discussion about entanglement cost and converses.
GPT 6.2 Astra assisted in the development of our proofs and revision of the document. The current exposition of the argument is due to the author and was significantly simplified from Astra's original proof. 
L.S. acknowledges support from the Quantum Center at ETH Zurich,  SNSF Grant No. 200021E\_232425 and No. 2000-1E\_239000.

\bibliographystyle{arxiv_no_month}
\bibliography{bibliofile}

\end{document}